\pdfoutput=1
\documentclass[11pt,a4paper]{article}
\usepackage[utf8]{inputenc}
\usepackage[T1]{fontenc}
\usepackage{lmodern}
\usepackage[margin=2.6cm]{geometry}
\usepackage{amsmath,amssymb,amsthm}
\usepackage{tikz}
\usetikzlibrary{patterns}
\usepackage{booktabs}
\usepackage{float}
\usepackage{caption}
\usepackage[hidelinks]{hyperref}

\newtheorem{theorem}{Theorem}
\newtheorem{lemma}[theorem]{Lemma}
\newtheorem{proposition}[theorem]{Proposition}
\newtheorem{corollary}[theorem]{Corollary}

\newcommand{\F}{\mathbb{F}}
\newcommand{\C}{\mathbb{C}}
\newcommand{\R}{\mathbb{R}}
\newcommand{\perm}{\operatorname{perm}}
\newcommand{\rank}{\operatorname{rank}}
\newcommand{\dc}{\operatorname{dc}}
\newcommand{\Span}{\operatorname{span}}
\newcommand{\cD}{\mathcal{D}}
\newcommand{\T}{\mathsf{T}}

\title{Machine-checked lower bounds for regular determinantal representations
of the permanents of size 5, 6 and 7}
\author{Martin Hofmann\\[2pt]
{\normalsize Technische Universit\"at Ilmenau, Germany}\\
{\normalsize \href{mailto:martin.hofmann@tu-ilmenau.de}{\texttt{martin.hofmann@tu-ilmenau.de}}}\\
{\normalsize ORCID \href{https://orcid.org/0000-0002-4440-3317}{0000-0002-4440-3317}}}
\date{December 2026}

\begin{document}
\maketitle

\begin{abstract}
Let $\F$ be an infinite field of characteristic different from $2$.
We prove that each regular determinantal representation of the $n\times n$
permanent over $\F$ has size at least $20$ for $n=5$, at least $23$ for
$n=6$, and at least $26$ for $n=7$.
The proofs are formalized in Lean~4 with the Mathlib library.
They use no axioms other than the three standard axioms of Lean.
Four kernel implementations accept the proofs.
Over $\C$, each determinantal representation of the permanent is regular.
This fact is known but is not part of the formalization.
Together with this fact, the results give $\dc_{\C}(\perm_5)\ge 20$,
$\dc_{\C}(\perm_6)\ge 23$ and $\dc_{\C}(\perm_7)\ge 26$.
\end{abstract}

\section{Introduction}

Let $\F$ be a field and let $f$ be a polynomial in $N$ variables over $\F$.
A \emph{determinantal representation} of $f$ of size $m$ is an $m\times m$
matrix $A(X)=A_0+A_1(X)$ such that $A_0\in\F^{m\times m}$, the map
$A_1\colon\F^N\to\F^{m\times m}$ is linear, and $\det A(X)=f(X)$.
The \emph{determinantal complexity} $\dc_{\F}(f)$ is the smallest such $m$.
Valiant~\cite{Valiant} introduced this quantity and conjectured that
$\dc(\perm_n)$ is not bounded by a polynomial in $n$.
Here $\perm_n(X)=\sum_{\sigma}\prod_{i} x_{i\sigma(i)}$ is the permanent of an
$n\times n$ matrix.

The representation is \emph{regular} if $\rank A_0=m-1$.
Note that $\det A_0=\perm_n(0)=0$, thus $\rank A_0\le m-1$ in all cases.

\begin{theorem}\label{thm:main}
Let $\F$ be an infinite field with $2\ne 0$ and let $n\in\{5,6,7\}$.
Let $A_0\in\F^{m\times m}$ and let $A_1\colon\F^{n\times n}\to\F^{m\times m}$
be linear.
Assume that $\det(A_0+A_1(X))=\perm_n(X)$ for all $X$ and that
$\rank A_0=m-1$.
Then $m\ge 20$ if $n=5$, $m\ge 23$ if $n=6$, and $m\ge 26$ if $n=7$.
\end{theorem}

These are the statements that the Lean kernel checked.
The condition $2\ne 0$ is necessary, because $\perm_n=\det_n$ in
characteristic $2$.

\paragraph{Known bounds.}
Mignon and Ressayre~\cite{MignonRessayre} proved $\dc_{\C}(\perm_n)\ge n^2/2$.
Cai, Chen and Li~\cite{CaiChenLi} proved a quadratic lower bound in each
characteristic different from $2$.
Yabe~\cite{Yabe} proved $\dc_{\R}(\perm_n)\ge (n-1)^2+1$.
Grenet~\cite{Grenet} proved $\dc(\perm_n)\le 2^n-1$.
Alper, Bogart and Velasco~\cite{ABV} proved $\dc(\perm_3)=7$.
A recent preprint of Sheshadri~\cite{Sheshadri4} states $\dc_{\C}(\perm_4)=15$.
A second preprint~\cite{SheshadriCubic} states lower bounds of order $n^3$;
these bounds are stated for large $n$ only.
A recent preprint of Ju~\cite{Ju} states the lower bound
$\lceil 2(n-2)(n-3)/3\rceil+1$ for the border determinantal complexity of
$\perm_n$ over $\C$, for $n\ge 4$.
A recent preprint of Xie~\cite{Xie} states that the critical locus of
$\perm_n$ has codimension $2n$.
Table~\ref{tab:bounds} shows the numbers for $n=5,6,7$.

\begin{table}[H]
\centering
\caption{Bounds for the size $m$ of a determinantal representation
$\det(A_0+A_1(X))=\perm_n(X)$ of the $n\times n$ permanent, for $n=5,6,7$.
A lower bound $\ell$ means $m\ge\ell$ for each representation of the given
type; the upper bound means that a representation of this size exists.
The border complexity is the smallest size of representations that
approximate $\perm_n$.
The third row is the result of this paper; it holds over each infinite field
of characteristic different from $2$, for representations with
$\rank A_0=m-1$.}
\label{tab:bounds}
\begin{tabular}{lccc}
\toprule
 & $n=5$ & $n=6$ & $n=7$\\
\midrule
Lower bound over $\C$, Mignon and Ressayre~\cite{MignonRessayre} & $13$ & $18$ & $25$\\
Lower bound over $\R$, Yabe~\cite{Yabe} & $17$ & $26$ & $37$\\
Lower bound for regular representations, Theorem~\ref{thm:main} & $20$ & $23$ & $26$\\
Lower bound for the border complexity over $\C$, Ju~\cite{Ju} & $5$ & $9$ & $15$\\
Upper bound, Grenet~\cite{Grenet} & $31$ & $63$ & $127$\\
\bottomrule
\end{tabular}
\end{table}

If $\F$ is a subfield of $\R$, then the bound of \cite{Yabe} is better than
Theorem~\ref{thm:main} for $n=6$ and $n=7$.
The bounds of Theorem~\ref{thm:main} increase by $3$ in each step, and the
bound $n^2/2$ increases faster.

\paragraph{Method.}
The proof starts with the method that Sheshadri~\cite{Sheshadri4} gives for
$n=4$: a normal form from a Schur complement, a totally isotropic subspace, a
rank bound from the Hessian, and a degeneration by a torus action.
In addition, we use the term of degree $3$ of the permanent on lines through
the points of a linear subspace.

\section{The idea of the proof}\label{sec:idea}

This section contains no proofs. It describes the proof in simple words, in
four steps. The other sections prove these steps.

\paragraph{Step 1: a small formula hides a large space.}
A representation of size $m$ has $h=m-1$ free places.
The linear part of the representation writes the $n^2$ entries of $X$ into
these places.
If $h$ is small, then many matrices $X$ leave two special vectors of the
representation empty.
These matrices are a linear space $K$. Let $d$ be its dimension.
We show $d\ge n^2-h$.

\paragraph{Step 2: the permanent is flat on this space.}
At each matrix of $K$, the value of the permanent is zero and all its first
derivatives are zero.
In addition, the second derivatives and the term of degree $3$ of the
permanent at a matrix of $K$ are given by simple formulas in the
representation.
A large rank of the matrix of second derivatives needs many places.
If there are only few more places than $n^2-d$, then the term of degree $3$
is zero for many directions.

\paragraph{Step 3: from a space to a pattern of cells.}
For each matrix of $K$ we keep only the position of its first entry that is
not zero.
The result is a set $S$ of cells in the $n\times n$ grid, with at least $d$
cells.
What Step~2 says about the matrices of $K$ is also true for the matrices
that have their nonzero entries in the cells of $S$.
Now the problem is a problem about a pattern of cells in a grid.

\begin{figure}[!ht]
\centering
\begin{tikzpicture}[scale=0.6]
  \begin{scope}
    \foreach \i in {0,1,2} \foreach \j in {0,...,4}
      \fill[black!70] (\j,4-\i) rectangle ++(1,1);
    \fill[white] (4,4) rectangle ++(1,1);
    \draw[step=1,black!50] (0,0) grid (5,5);
    \draw[thick] (0,0) rectangle (5,5);
    \node[font=\small] at (2.5,-0.7) {(a) many cells};
  \end{scope}
  \begin{scope}[xshift=9cm]
    \fill[black!70] (0,4) rectangle ++(1,1);
    \fill[black!70] (1,3) rectangle ++(1,1);
    \fill[pattern=north east lines,pattern color=black!60] (2,0) rectangle (5,3);
    \draw[step=1,black!50] (0,0) grid (5,5);
    \draw[thick] (0,0) rectangle (5,5);
    \draw[very thick] (2,0) rectangle (5,3);
    \node[font=\small] at (2.5,-0.7) {(b) few cells};
  \end{scope}
\end{tikzpicture}
\caption{The two cases of the proof, for the $5\times 5$ grid of the entries
of a matrix. A dark cell is a position in which some matrix of the hidden
space $K$ has its first nonzero entry.
(a) Many dark cells, here three rows without one cell: at the matrix with
ones in the dark cells, the matrix of second derivatives of the permanent
has a large rank, and a large rank needs a large representation.
(b) Few dark cells, here two cells in different rows and columns: at the
matrix with ones in the dark cells, the term of degree $3$ of the permanent
is the permanent of the marked $3\times 3$ block, and this cannot be zero for
as many directions as a small representation needs.}
\label{fig:cases}
\end{figure}
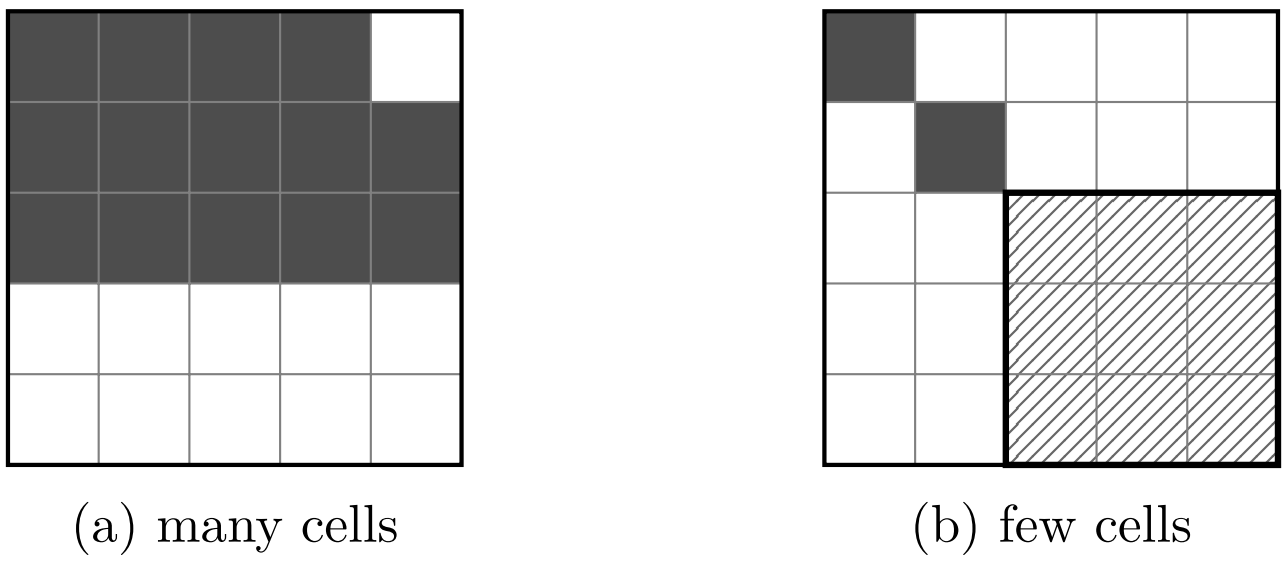

\paragraph{Step 4: many cells or few cells.}
Figure~\ref{fig:cases} shows the two cases for $n=5$.

\emph{Many cells.} If $S$ has many cells, then it contains a large regular
pattern, for example three rows of the grid.
At a matrix with ones in such a pattern, the matrix of the second
derivatives of the permanent has a large rank.
This gives a lower bound for $h$.

\emph{Few cells.} If $S$ has few cells, then $d$ is small, and $h$ is near
to $n^2-d$.
Then the term of degree $3$ of the permanent is zero on a large linear space
of directions.
But $S$ contains cells in different rows and columns.
At a matrix with ones in these cells, the term of degree $3$ is the
permanent of a $3\times 3$ block.
The $3\times 3$ permanent is not zero on a large linear space.
This is a contradiction.

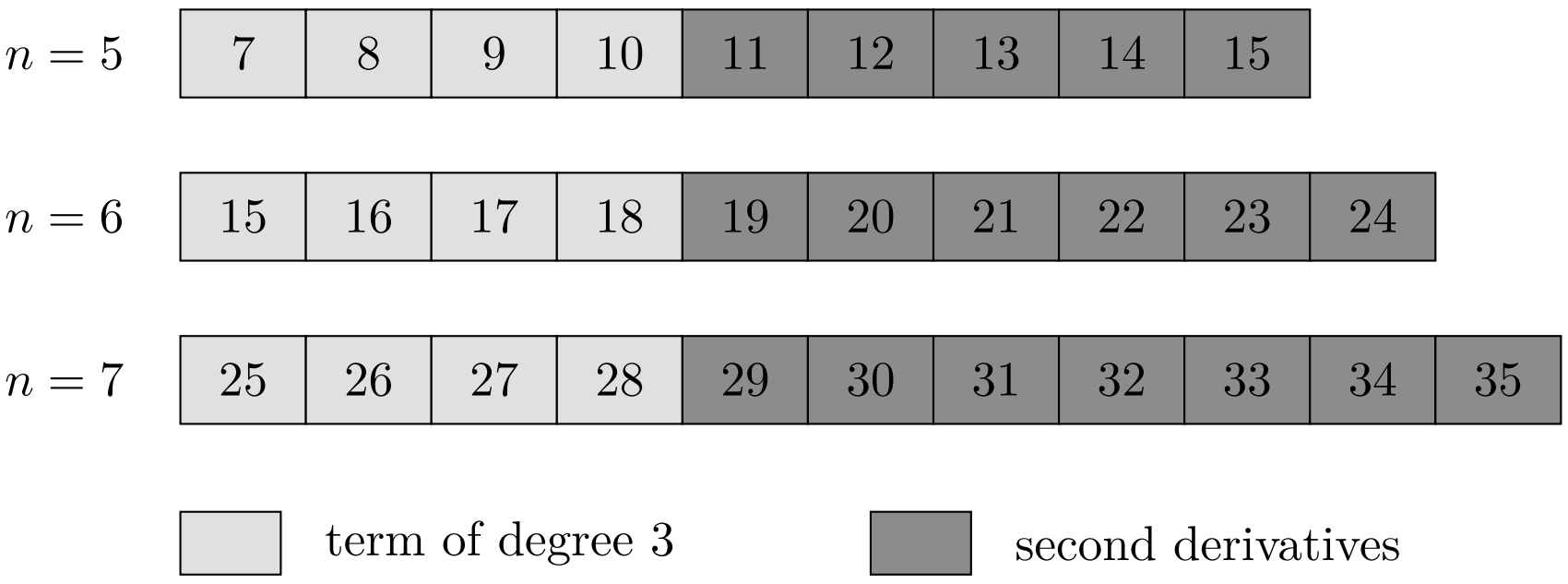
\begin{figure}[!ht]
\centering
\begin{tikzpicture}[x=0.9cm,y=0.9cm,font=\small]
  \node[anchor=east] at (-0.3,4.35) {$n=5$};
  \foreach \s [count=\k from 0] in {7,8,9,10}
    { \fill[black!12] (\k,4) rectangle ++(1,0.7); \draw (\k,4) rectangle ++(1,0.7);
      \node at (\k+0.5,4.35) {\s}; }
  \foreach \s [count=\k from 4] in {11,12,13,14,15}
    { \fill[black!45] (\k,4) rectangle ++(1,0.7); \draw (\k,4) rectangle ++(1,0.7);
      \node at (\k+0.5,4.35) {\s}; }
  \node[anchor=east] at (-0.3,3.05) {$n=6$};
  \foreach \s [count=\k from 0] in {15,16,17,18}
    { \fill[black!12] (\k,2.7) rectangle ++(1,0.7); \draw (\k,2.7) rectangle ++(1,0.7);
      \node at (\k+0.5,3.05) {\s}; }
  \foreach \s [count=\k from 4] in {19,20,21,22,23,24}
    { \fill[black!45] (\k,2.7) rectangle ++(1,0.7); \draw (\k,2.7) rectangle ++(1,0.7);
      \node at (\k+0.5,3.05) {\s}; }
  \node[anchor=east] at (-0.3,1.75) {$n=7$};
  \foreach \s [count=\k from 0] in {25,26,27,28}
    { \fill[black!12] (\k,1.4) rectangle ++(1,0.7); \draw (\k,1.4) rectangle ++(1,0.7);
      \node at (\k+0.5,1.75) {\s}; }
  \foreach \s [count=\k from 4] in {29,30,31,32,33,34,35}
    { \fill[black!45] (\k,1.4) rectangle ++(1,0.7); \draw (\k,1.4) rectangle ++(1,0.7);
      \node at (\k+0.5,1.75) {\s}; }
  \fill[black!12] (0,0.2) rectangle ++(0.8,0.5); \draw (0,0.2) rectangle ++(0.8,0.5);
  \node[anchor=west] at (1,0.45) {term of degree $3$};
  \fill[black!45] (5.5,0.2) rectangle ++(0.8,0.5); \draw (5.5,0.2) rectangle ++(0.8,0.5);
  \node[anchor=west] at (6.5,0.45) {second derivatives};
\end{tikzpicture}
\caption{The cases of the proof for $n=5,6,7$.
Assume that a regular representation of the $n\times n$ permanent has a size
smaller than $20$, $23$ or $26$. Each box is then a possible number of dark
cells in the sense of Figure~\ref{fig:cases}; other numbers are not
possible.
For the numbers in the dark boxes, the second derivatives of the permanent
give a contradiction.
For the numbers in the light boxes, the term of degree $3$ gives a
contradiction, if the second derivatives do not give one.
Exception: for $n=5$ and the numbers $11$ and $12$, one arrangement of the
cells needs the term of degree $3$.}
\label{fig:bars}
\end{figure}

Figure~\ref{fig:bars} shows which of the two arguments the proof uses for
each possible number of cells in $S$.

\section{Normal form}

This section starts the proof of Step~1 of Section~\ref{sec:idea}.

Let $n\ge 5$ be an integer and $V=\F^{n\times n}$.
Let $\F$ be an infinite field with $2\ne 0$.
Let $A_0,A_1$ be a regular determinantal representation of $\perm_n$ of size
$m$, and let $h=m-1$.

\begin{lemma}\label{lem:normal}
There are linear maps $b\colon V\to\F^{1\times h}$, $c\colon V\to\F^{h\times 1}$
and $D\colon V\to\F^{h\times h}$ such that, for all $X\in V$,
\[
bD^kc=0\quad(0\le k\le n-3),\qquad bD^{n-2}c=\perm_n(X),
\]
where $b=b(X)$, $c=c(X)$ and $D=D(X)$.
\end{lemma}

\begin{proof}
There are invertible matrices $P,Q$ such that $PA_0Q$ is the diagonal matrix
with entries $0,1,\dots,1$.
Let $\kappa=\det P\det Q$.
For a scalar $t$, write
\[
P\,(A_0+tA_1(X))\,Q=\begin{pmatrix} t\,a & -t\,b'\\ t\,c & I_h-tD\end{pmatrix}.
\]
The entries $a,b',c,D$ are linear in $X$.
The Schur complement formula and $\perm_n(tX)=t^n\perm_n(X)$ give
\[
\kappa\,t^n\perm_n(X)=\det(I_h-tD)\cdot
\Bigl(t\,a+\sum_{k\ge 0}t^{k+2}\,b'D^kc\Bigr)
\]
as an identity of formal power series in $t$.
The constant term of $\det(I_h-tD)$ is $1$.
A comparison of the coefficients of $t,t^2,\dots,t^n$ gives $a=0$,
$b'D^kc=0$ for $k\le n-3$, and $b'D^{n-2}c=\kappa\perm_n(X)$.
Let $b=\kappa^{-1}b'$.
\end{proof}

\section{Totally isotropic subspaces}

This section defines the space $K$, completes Step~1 of
Section~\ref{sec:idea}, and proves the part of Step~2 that uses the second
derivatives.

Let $b,c,D$ be as in Lemma~\ref{lem:normal}.
Let $K=\ker b\cap\ker c\subseteq V$ and $d=\dim K$.
Let $W=\F^{1\times h}\times\F^{h\times 1}$ with the symmetric bilinear form
\[
\langle(\beta,\gamma),(\beta',\gamma')\rangle=\beta\gamma'+\beta'\gamma .
\]
This form is nondegenerate and $\dim W=2h$.
Thus $\dim T+\dim T^{\perp}=2h$ for each subspace $T$ of $W$, and each
totally isotropic subspace of $W$ has dimension at most $h$.
Let $\Phi(y)=(b(y),c(y))$ and $U=\Phi(V)$.
Then $\dim U=n^2-d$.
For $z\in V$, let $\cD_z(\beta,\gamma)=(\beta D(z),D(z)\gamma)$.
The map $\cD_z$ is self-adjoint for the form. Thus, for $i,j\ge 0$,
\begin{equation}\label{eq:pair}
\langle\cD_z^i\Phi(y),\cD_z^j\Phi(y')\rangle
=b(y)D(z)^{i+j}c(y')+b(y')D(z)^{i+j}c(y).
\end{equation}
For $z\in K$, let $H_z(y,y')$ be the right side of \eqref{eq:pair} for
$i+j=n-2$.
For $z,y\in V$, let $c_3(z,y)$ be the coefficient of $\lambda^3$ in the
polynomial $\perm_n(z+\lambda y)$.
For square matrices $A,B$ of the same size and $k\ge 0$, let
\[
S_k(A,B)=\sum_{i+j=k-1}A^iBA^j .
\]
Thus $S_0(A,B)=0$, and $(A+\lambda B)^k=A^k+\lambda S_k(A,B)+\lambda^2(\dots)$.
The matrix $S_k(A,B)$ is linear in $B$, and
\begin{equation}\label{eq:S}
S_{k+1}(A,B)\,A+A\,S_{k+1}(A,B)=S_{k+2}(A,B)+A\,S_k(A,B)\,A .
\end{equation}

\begin{lemma}\label{lem:line}
Let $z\in K$ and $y,y'\in V$. Write $Z=D(z)$.
\begin{enumerate}
\item The right side of \eqref{eq:pair} is zero if $i+j\le n-3$.
\item $b(y)\,S_k(Z,D(y))\,c(y)=0$ for $k\le n-3$.
\item The polynomial $\perm_n$ and its first partial derivatives are zero at
$z$. The form $H_z$ is the Hessian form of $\perm_n$ at $z$.
\item $c_3(z,y)=b(y)\,S_{n-2}(Z,D(y))\,c(y)$.
\end{enumerate}
\end{lemma}

\begin{proof}
Let $\lambda\in\F$. Because $b(z)=0$ and $c(z)=0$, the identities of
Lemma~\ref{lem:normal} at the point $z+\lambda y$ are
\[
\lambda^2\,b(y)\,(Z+\lambda D(y))^k\,c(y)=
\begin{cases}0&(k\le n-3),\\ \perm_n(z+\lambda y)&(k=n-2).\end{cases}
\]
The field is infinite. Thus, for $k\le n-3$, the polynomial
$b(y)(Z+\lambda D(y))^kc(y)$ in $\lambda$ is zero.
Its constant term is $b(y)Z^kc(y)$ and its coefficient of $\lambda$ is
$b(y)S_k(Z,D(y))c(y)$. This proves~(2).
The right side of \eqref{eq:pair} is the polar form of the quadratic form
$y\mapsto b(y)Z^{i+j}c(y)$. This proves~(1).
For $k=n-2$, the identity shows that $\perm_n(z+\lambda y)$ has no terms of
degree $0$ or $1$ in $\lambda$, that its term of degree $2$ is
$\lambda^2\,b(y)Z^{n-2}c(y)$, and that its term of degree $3$ is as in~(4).
\end{proof}

\begin{lemma}\label{lem:rank}
Let $z\in K$ and $y_1,\dots,y_k,y'_1,\dots,y'_k\in V$ such that the matrix
$\bigl(H_z(y_i,y'_j)\bigr)_{i,j}$ is invertible. The case $k=0$ is permitted.
\begin{enumerate}
\item $n^2-d+k\le h$.
\item If $n\ge 6$, then $2(n^2-d)+3k\le 2h$.
\item If $n\ge 7$, then $n^2-d+2k\le h$.
\end{enumerate}
\end{lemma}

\begin{proof}
Let $T_1=U+\Span\{\cD_z\Phi(y_i)\}$ and
$T_2=T_1+\Span\{\cD_z^2\Phi(y_i)\}$.
Assume $u+\sum_ia_i\cD_z\Phi(y_i)+\sum_ia'_i\cD_z^2\Phi(y_i)=0$ with
$u\in U$ and scalars $a_i,a'_i$.
Pair this vector with $\cD_z^{n-4}\Phi(y'_j)$.
By \eqref{eq:pair} and Lemma~\ref{lem:line}(1), the result is
$\sum_ia'_iH_z(y_i,y'_j)=0$ for all $j$. Thus all $a'_i$ are zero.
Then pair the vector with $\cD_z^{n-3}\Phi(y'_j)$. This gives $a_i=0$ for all
$i$.
Therefore $\dim T_1=n^2-d+k$ and $\dim T_2=n^2-d+2k$.

The form is zero on $T_1\times T_1$, because $2\le n-3$. This proves~(1).
If $n\ge 6$, the form is zero on $T_1\times T_2$, because $3\le n-3$.
Thus $T_1\subseteq T_2^{\perp}$ and $\dim T_1+\dim T_2\le 2h$.
If $n\ge 7$, the form is zero on $T_2\times T_2$, because $4\le n-3$.
Thus $\dim T_2\le h$.
\end{proof}

\section{The term of degree 3}

This section proves the part of Step~2 of Section~\ref{sec:idea} that uses the term of
degree $3$.

\begin{lemma}\label{lem:cubic}
Let $z\in K$ and $y\in V$.
Assume that $\cD_z\Phi(y)\in U$.
Then $c_3(z,y)=0$.
\end{lemma}

\begin{proof}
Write $B=b(y)$, $C=c(y)$, $Z=D(z)$ and $Y=D(y)$.
There is $w\in V$ with $b(w)=BZ$ and $c(w)=ZC$. Let $W'=D(w)$.
Let $u=sy+\varepsilon w$ with scalars $s,\varepsilon$. Then
$b(u)=sB+\varepsilon BZ$, $c(u)=sC+\varepsilon ZC$ and $D(u)=sY+\varepsilon W'$.
We write $S_k(M)$ for $S_k(Z,M)$.
By Lemma~\ref{lem:line}(2), the polynomial $b(u)S_k(D(u))c(u)$ in
$s,\varepsilon$ is zero for $k\le n-3$.
Its coefficient of $s^2\varepsilon$ for $k=n-3$, its coefficient of
$s\varepsilon^2$ for $k=n-4$, and its coefficient of $\varepsilon^3$ for
$k=n-5$ are
\begin{align*}
B\,S_{n-3}(W')\,C+B\,\bigl(S_{n-3}(Y)Z+ZS_{n-3}(Y)\bigr)\,C&=0,\\
B\,\bigl(S_{n-4}(W')Z+ZS_{n-4}(W')\bigr)\,C+BZ\,S_{n-4}(Y)\,ZC&=0,\\
BZ\,S_{n-5}(W')\,ZC&=0 .
\end{align*}
By \eqref{eq:S}, the first equation is
\[
B\,S_{n-3}(W')\,C+B\,S_{n-2}(Y)\,C+BZ\,S_{n-4}(Y)\,ZC=0,
\]
and the second equation is
\[
B\,S_{n-3}(W')\,C+BZ\,S_{n-5}(W')\,ZC+BZ\,S_{n-4}(Y)\,ZC=0 .
\]
The difference of these two equations and the third equation give
$B\,S_{n-2}(Y)\,C=0$.
This is $c_3(z,y)=0$ by Lemma~\ref{lem:line}(4).
\end{proof}

From now on, let
\[
c=h-(n^2-d).
\]
Lemma~\ref{lem:rank}(1) with $k=0$ gives $c\ge 0$.
The \emph{codimension} of a subspace $Y$ of a vector space $X$ is
$\dim X-\dim Y$.

\begin{lemma}\label{lem:Yz}
Let $z\in K$ and $Y_z=\{y\in V:\cD_z\Phi(y)\in U\}$.
Then the codimension of $Y_z$ in $V$ is at most $c$.
For all $y\in Y_z$ and $y'\in V$ we have $c_3(z,y)=0$ and $H_z(y,y')=0$.
\end{lemma}

\begin{proof}
The subspace $U+\cD_zU$ is totally isotropic by \eqref{eq:pair} and
Lemma~\ref{lem:line}(1). Thus its dimension is at most $h$.
The space $Y_z$ is the kernel of the linear map
$V\to(U+\cD_zU)/U$, $y\mapsto\cD_z\Phi(y)+U$.
The dimension of $(U+\cD_zU)/U$ is at most $h-\dim U=c$.

Let $y\in Y_z$. Then $c_3(z,y)=0$ by Lemma~\ref{lem:cubic}.
By \eqref{eq:pair}, $H_z(y,y')=\langle\cD_z\Phi(y),\cD_z^{n-3}\Phi(y')\rangle$.
This is zero by Lemma~\ref{lem:line}(1), because $\cD_z\Phi(y)\in U$.
\end{proof}

\section{Degeneration to coordinate subspaces}

This section proves Step~3 of Section~\ref{sec:idea}.

\begin{lemma}\label{lem:limit}
Let $A$ be a matrix with $N$ columns whose entries are polynomials in one
variable $t$ over $\F$.
Assume that the rank of $A(t)$ is at most $c$ for all $t\ne 0$ in $\F$.
Let $Y_0$ be the set of all vectors $Y(0)$, where $Y$ is a vector of $N$
polynomials with $A\,Y=0$.
Then $Y_0$ is a linear subspace of $\F^N$ and $\dim Y_0\ge N-c$.
\end{lemma}

\begin{proof}
Let $e$ be the largest degree of an entry of $A$.
For $m\ge 0$, let $K_m$ be the space of all vectors $Y$ of $N$ polynomials of
degree less than $m$ with $A\,Y=0$.

First, $\dim K_m\le m\cdot\dim Y_0$.
This is clear for $m=0$.
The map $K_{m+1}\to Y_0$, $Y\mapsto Y(0)$, has the kernel $\{tY':Y'\in K_m\}$.
Thus $\dim K_{m+1}\le\dim Y_0+\dim K_m$.

Second, $mN\le\dim K_m+c\,(m+e+1)$.
Let $t_1,\dots,t_{m+e+1}$ be different nonzero elements of $\F$.
Let $Y$ be a vector of polynomials of degree less than $m$.
The entries of $A\,Y$ have degree at most $m+e$.
Thus $A\,Y=0$ if $A(t_i)Y(t_i)=0$ for all $i$.
For each $i$, the condition $A(t_i)Y(t_i)=0$ is a system of at most $c$
independent linear equations for the $mN$ coefficients of $Y$.

Let $m=c\,(e+1)+1$. The two inequalities give
$m\,(N-c-\dim Y_0)\le c\,(e+1)<m$. Thus $N-c-\dim Y_0\le 0$.
\end{proof}

A \emph{cell} is a pair $(i,j)$ with $1\le i,j\le n$.
Let $E_p$ be the matrix with entry $1$ in the cell $p$ and $0$ in all other
cells.
The \emph{weight} of the cell $(i,j)$ is $w(i,j)=(i-1)+n(j-1)$.
The $n^2$ weights are different.
For $t\in\F$, let $\tau_t\colon V\to V$ multiply the entry in each cell $p$
by $t^{w(p)}$.
The \emph{leading cell} of a nonzero matrix is its nonzero cell of smallest
weight.
Let $S$ be the set of leading cells of the nonzero elements of $K$, and let
$V_S=\Span\{E_p:p\in S\}$.
For $z,y\in V$ and a cell $p$, let
\[
\eta_p(z,y)=\sum_{q}\frac{\partial^2\perm_n}{\partial x_p\,\partial x_q}(z)\,y_q .
\]
This is the row $p$ of the Hessian matrix of $\perm_n$ at $z$, applied
to~$y$.

\begin{lemma}\label{lem:torus}
\begin{enumerate}
\item $|S|\ge d$.
\item Let $f$ be a polynomial on $V$ and let $r\ge 0$ such that
$f(\tau_tX)=t^rf(X)$ for all $t$ and $X$. If $f$ is zero on $K$, then $f$ is
zero on $V_S$.
\item Let $z_0\in V_S$. Then there is a subspace $Y_0$ of $V$ of codimension
at most $c$ such that $c_3(z_0,y)=0$ and $\eta_p(z_0,y)=0$ for all $y\in Y_0$
and all cells $p$.
\end{enumerate}
\end{lemma}

\begin{proof}
(1) The linear map $K\to\F^S$ that keeps the entries in the cells of $S$ is
injective, because the entry of a nonzero $v\in K$ in its leading cell is
not zero.

(2) For each $p\in S$ there is $v_p\in K$ with leading cell $p$ and entry $1$
in $p$.
Let $u_p\in\F$ for $p\in S$.
Define $Z(t)=\sum_{p\in S}u_p\,t^{-w(p)}\tau_t(v_p)$.
Each entry of $Z(t)$ is a polynomial in $t$, and $Z(0)=\sum_pu_pE_p$.
For $t\ne 0$ we have $Z(t)=\tau_t(k_t)$ with $k_t\in K$, thus
$f(Z(t))=t^rf(k_t)=0$.
The polynomial $f(Z(t))$ in $t$ has infinitely many zeros.
Thus it is zero at $t=0$.

(3) Let $Z(t)$ and $k_t$ be as in~(2) with $Z(0)=z_0$.
Each product in $\perm_n$ has the same sum of weights $\omega$. Thus
\[
c_3(\tau_tz,\tau_ty)=t^{\omega}c_3(z,y),\qquad
t^{w(p)}\eta_p(\tau_tz,\tau_ty)=t^{\omega}\eta_p(z,y).
\]
Choose a linear map $\pi$ on $W$ with kernel $U$ and with values in $\F^q$
for some $q$.
For $z\in K$, the space $Y_z$ of Lemma~\ref{lem:Yz} is the kernel of
$y\mapsto\pi(\cD_z\Phi(y))$.
This map is linear in $z$ and its rank is at most $c$.
There is an integer $M$ such that the entries of the matrix $A(t)$ of the
map $Y\mapsto t^M\pi(\cD_{k_t}\Phi(\tau_t^{-1}Y))$ are polynomials in $t$.
For $t\ne 0$, the rank of $A(t)$ is at most $c$, and its kernel is
$\tau_t(Y_{k_t})$.

Let $Y$ be a vector of polynomials with $A\,Y=0$.
For $t\ne 0$ we have $\tau_t^{-1}Y(t)\in Y_{k_t}$. By Lemma~\ref{lem:Yz} and
Lemma~\ref{lem:line}(3),
$c_3(Z(t),Y(t))=0$ and $\eta_p(Z(t),Y(t))=0$ for all $p$.
These are polynomials in $t$. Thus they are zero at $t=0$.
Use Lemma~\ref{lem:limit}.
\end{proof}

The condition of Lemma~\ref{lem:torus}(2) holds for each partial derivative
of $\perm_n$ of any order, and for each minor of the Hessian matrix
$\bigl(\partial^2\perm_n/\partial x_p\partial x_q\bigr)$ whose rows and
columns are given by fixed lists of cells.

\section{Three forms of degree 3}

This section proves that three special forms of degree $3$ are not zero on
large subspaces. Step~4 of Section~\ref{sec:idea} uses these facts.

For $u,v,w\in\F^4$, let
\[
T(u,v,w)=\sum_{i,j,l\ \text{different}}u_iv_jw_l .
\]
This is the sum of the four $3\times 3$ subpermanents of the $3\times 4$
matrix with the rows $u,v,w$.
For $x\in\F^9$, let $D_3(x)=x_1x_2x_3+x_4x_5x_6+x_7x_8x_9$.

\begin{lemma}\label{lem:forms}
\begin{enumerate}
\item The form $\perm_3$ is zero on no subspace of $\F^{3\times 3}$ of
codimension at most $2$.
\item The form $T$ is zero on no subspace of $(\F^4)^3$ of codimension at
most $3$.
\item The form $D_3$ is zero on no subspace of $\F^9$ of codimension at most
$1$.
\end{enumerate}
\end{lemma}

\begin{proof}
(1) Let $Y$ be such a subspace on which $\perm_3$ is zero.
The set of the leading cells of $Y$ has at least $7$ cells in the $3\times 3$
grid. Two rows or columns of this grid cover at most $6$ cells.
Thus the set contains three cells in different rows and columns.
The argument of Lemma~\ref{lem:torus}(2) holds for $n=3$ and the subspace $Y$.
Thus $\perm_3$ is zero at the matrix with ones in these three cells.
But its value is $1$.

(2) Let $Y$ be a subspace of dimension at least $9$ on which $T$ is zero.
Let $U_0$ be the set of all $u$ with $(u,0,0)\in Y$.
Let $Y'$ be the set of all $(v,w)$ such that $(u,v,w)\in Y$ for some $u$.
Let $U_1$ be the set of all $v$ with $(v,0)\in Y'$, and let $U_2$ be the set
of all $w$ such that $(v,w)\in Y'$ for some $v$.
Then $\dim U_0+\dim U_1+\dim U_2=\dim Y\ge 9$.
Let $u\in U_0$, $v\in U_1$ and $w\in U_2$.
There are $u',u'',v''$ with $(u',v,0)\in Y$ and $(u'',v'',w)\in Y$.
The form $T$ is linear in each of its three arguments. Thus
\[
T(u,v,w)=T(u''+u'+u,v''+v,w)-T(u''+u',v''+v,w)-T(u''+u,v'',w)+T(u'',v'',w),
\]
and the four terms on the right side are values of $T$ on $Y$.
Therefore $T$ is zero on $U_0\times U_1\times U_2$.
The form $T$ is symmetric. Thus we can assume $\dim U_2\ge 3$.

For $w\in\F^4$, let $M_w$ be the $4\times 4$ matrix with the entries
$\sum_{l\ne i,j}w_l$ for $i\ne j$ and with zero diagonal.
Then $T(u,v,w)=u^{\T}M_wv$.
For $w\in U_2$, the space $M_wU_1$ is orthogonal to $U_0$. Thus
$\dim U_1-\dim\ker M_w\le 4-\dim U_0$, and $\dim\ker M_w\ge 5-\dim U_2$.

If $\dim U_2=4$, let $w=(1,1,-1,0)$. Then $\det M_w=4\ne 0$.
If $\dim U_2=3$, then $\dim\ker M_w\ge 2$ for all $w\in U_2$.
The space $U_2$ is in at most one of the six hyperplanes $w_i+w_j=0$.
Because $\F$ is infinite, a vector space over $\F$ is not the union of
finitely many proper subspaces.
Thus there are $w\in U_2$ and an index $l$ such that $w_i+w_l\ne 0$ for the
three indices $i\ne l$.
The minor of $M_w$ with the rows and columns different from $l$ is
$2\prod_{i\ne l}(w_i+w_l)\ne 0$. Thus $\dim\ker M_w\le 1$.
Each case is a contradiction.

(3) Let $Y$ be such a subspace on which $D_3$ is zero, and let
$e_1,\dots,e_9$ be the unit vectors.
If $Y$ contains all $e_i$, then it contains $e_1+e_2+e_3$, and $D_3$ is $1$
there.
If $e_i\notin Y$, let $a$ be the sum of the three unit vectors of one of the
blocks $\{1,2,3\}$, $\{4,5,6\}$, $\{7,8,9\}$ that does not contain $i$.
Then $a-\sigma e_i\in Y$ for some scalar $\sigma$, and $D_3(a-\sigma e_i)=1$.
\end{proof}

\section{Proof of Theorem~\ref{thm:main}}

This section proves Step~4 of Section~\ref{sec:idea} and the theorem.

Let $n\in\{5,6,7\}$.
A \emph{matching} is a set of cells in different rows and different columns.
A \emph{line} is a row or a column.
Let $P$ be an $n\times n$ matrix with entries $0$ and $1$.
We say that $S$ \emph{contains a copy of} $P$ if there are permutations
$\rho,\gamma$ of $\{1,\dots,n\}$ such that $(\rho(i),\gamma(j))\in S$ for all
cells $(i,j)$ with $P_{ij}=1$.
The polynomial $\perm_n$ does not change if we permute the rows and the
columns of $X$, or if we transpose $X$.
Thus, in the proofs of the next two lemmas, we write the proof for the case
that $\rho$ and $\gamma$ are the identity. The general case uses the permuted
cells and, if necessary, the transposed matrices.

\begin{lemma}\label{lem:minor}
Let $P$ be an $n\times n$ matrix with entries $0$ and $1$, and let
$p_1,\dots,p_k$, $q_1,\dots,q_k$ be cells such that the matrix
$\bigl(\partial^2\perm_n/\partial x_{p_i}\partial x_{q_j}\,(P)\bigr)_{i,j}$
has a nonzero determinant in $\F$.
Assume that $S$ contains a copy of $P$ or of $P^{\T}$.
Then $h\ge 25-d+k$ if $n=5$, $2h\ge 2(36-d)+3k$ if $n=6$, and
$h\ge 49-d+2k$ if $n=7$.
\end{lemma}

\begin{proof}
We have $P\in V_S$.
By Lemma~\ref{lem:torus}(2), the Hessian minor with the rows $p_i$ and the
columns $q_j$ is not zero at some $z\in K$.
Use Lemma~\ref{lem:line}(3) and Lemma~\ref{lem:rank}.
\end{proof}

\begin{lemma}\label{lem:S}
\begin{enumerate}
\item $S$ contains no matching of size $n-1$.
\item If $S$ contains a matching of size $n-2$, then the conclusion of
Lemma~\ref{lem:minor} holds with $k=4$.
\item If $S$ contains a matching of size $n-3$, then $c\ge 3$.
\item If $S$ contains all cells of $n-3$ rows, or of $n-3$ columns, then
$c\ge 4$.
\item Let $n=5$, and let $P_Z$ be the matrix with ones in the cells $(i,i)$
and $(i,4)$ for $i=1,2,3$. If $S$ contains a copy of $P_Z$ or of $P_Z^{\T}$,
then $c\ge 6$.
\end{enumerate}
\end{lemma}

\begin{proof}
(1) Let the matching be the cells $(i,i)$ with $i\le n-1$, and let $z_0$ be
the matrix with ones in these cells.
The value of $\partial\perm_n/\partial x_{(n,n)}$ at $z_0$ is $1$.
This contradicts Lemma~\ref{lem:line}(3) and Lemma~\ref{lem:torus}(2).

(2) Let the matching be the cells $(i,i)$ with $i\le n-2$, and let $z_0$ be
the matrix with ones in these cells. Let $i=n-1$ and $i'=n$.
At $z_0$, the matrix of second derivatives with the rows
$(i,i),(i',i'),(i,i'),(i',i)$ and the columns $(i',i'),(i,i),(i',i),(i,i')$
is the identity matrix.

(3) Let the matching be the cells $(i,i)$ with $i\le n-3$, and let $z_0$ be
the matrix with ones in these cells.
Let $Y_0$ be as in Lemma~\ref{lem:torus}(3).
Let $y$ be a matrix whose nonzero entries are in the last three rows and the
last three columns, and let $y'$ be this $3\times 3$ block.
Then $\perm_n(z_0+\lambda y)=\lambda^3\perm_3(y')$, thus
$c_3(z_0,y)=\perm_3(y')$.
The blocks $y'$ of the matrices $y\in Y_0$ of this form are a subspace of
$\F^{3\times 3}$ of codimension at most $c$, and $\perm_3$ is zero on it.
Lemma~\ref{lem:forms}(1) gives $c\ge 3$.

(4) Let $z_0$ be the matrix with ones in the cells $(i,i)$ for $i\le n-4$ and
in the cells $(n-3,j)$ for $j\ge n-3$. Then $z_0\in V_S$.
Let $y$ be a matrix whose nonzero entries are in the last three rows and the
last four columns, and let $u,v,w\in\F^4$ be these rows.
Then $\perm_n(z_0+\lambda y)=\lambda^3T(u,v,w)$.
As in~(3), Lemma~\ref{lem:forms}(2) gives $c\ge 4$.

(5) Let $z_0=P_Z$ and let $Y_0$ be as in Lemma~\ref{lem:torus}(3).
For a matrix $y$, the values of $\eta_p(z_0,y)$ for the cells
$p=(4,4),(5,5),(4,5),(5,4)$ are
\[
y_{55},\qquad y_{41}+y_{42}+y_{43}+y_{44},\qquad
y_{51}+y_{52}+y_{53}+y_{54},\qquad y_{45}.
\]
Let $R$ be the space of all $y$ for which these four values are zero.
Then $\dim R=21$ and $Y_0\subseteq R$.
For $x\in\F^9$, let $y(x)$ be the matrix
\[
y(x)=\begin{pmatrix}
0&0&0&0&x_3\\ 0&0&0&0&x_6\\ 0&0&0&0&x_9\\
x_1&x_4&x_7&-(x_1+x_4+x_7)&0\\
x_2&x_5&x_8&-(x_2+x_5+x_8)&0
\end{pmatrix}.
\]
Then $y(x)\in R$ and $\perm_5(z_0+\lambda y(x))=-2\lambda^3D_3(x)$.
Because $Y_0\subseteq R$, we have $25-c\le\dim Y_0\le 21$, thus $c\ge 4$.
The set of all $x$ with $y(x)\in Y_0$ is a subspace of $\F^9$ of codimension
at most $21-(25-c)=c-4$, and $D_3$ is zero on it.
Lemma~\ref{lem:forms}(3) gives $c-4\ge 2$.
\end{proof}

Let $J_3$ be the $3\times 3$ matrix with diagonal entries $0$ and all other
entries $1$. We have $\det J_3=2$.
Let $P_{n}$ be the $n\times n$ matrix with ones in the cells $(i,i)$ for
$i\le n-2$ and in the cells $(1,n-1)$ and $(1,n)$.
We use the following matrices in addition.
{\small
\[
Q_1=\begin{pmatrix}1&0&1&1&0\\0&1&1&1&0\\0&0&1&1&1\\0&0&0&0&0\\0&0&0&0&0\end{pmatrix},\quad
Q_2=\begin{pmatrix}1&0&0&0&0\\0&1&1&1&0\\0&0&1&1&1\\0&0&0&0&0\\0&0&0&0&0\end{pmatrix},\quad
Q_3=\begin{pmatrix}0&1&0&1&1\\0&0&1&1&1\\1&0&0&0&0\\0&0&0&0&0\\0&0&0&0&0\end{pmatrix},
\]
\[
Q_4=\begin{pmatrix}1&1&1&1&0\\1&1&1&1&0\\1&0&0&0&0\\1&0&0&0&0\\1&0&0&0&0\end{pmatrix},\quad
Q_5=\begin{pmatrix}1&0&0&0&0&0\\0&1&0&0&0&0\\0&0&1&1&1&0\\0&0&0&1&1&1\\
0&0&0&0&0&0\\0&0&0&0&0&0\end{pmatrix},
\]
\[
G_1=\begin{pmatrix}0&2&1&1&2\\2&0&1&1&2\\1&1&0&1&1\\1&1&1&0&1\\2&2&1&1&0\end{pmatrix},\quad
G_2=\begin{pmatrix}0&1&1&2\\1&0&1&1\\1&1&0&1\\2&1&1&0\end{pmatrix},\quad
G_3=\begin{pmatrix}0&2&1&1\\2&0&1&1\\1&1&0&1\\1&1&1&0\end{pmatrix}.
\]
}
We have $\det G_1=8$, $\det G_2=-4$ and $\det G_3=-4$.

Table~\ref{tab:witness} lists the matrices of second derivatives that the
proof uses.

\begin{table}[H]
\centering
\caption{Matrices of second derivatives of the permanent at matrices with
entries $0$ and $1$.
Each row gives such a matrix $P$ of size $n\times n$, a list $J$ of columns,
a matrix $G$ and a number $k$.
Let $i=n-1$ and $i'=n$ be the last two rows.
The $k\times k$ matrix of the second derivatives of $\perm_n$ at $P$, with the
rows $(i,j)$ for $j\in J$ followed by $(i',j)$ for $j\in J$, and with the
columns $(i',j)$ for $j\in J$ followed by $(i,j)$ for $j\in J$, consists of
two diagonal blocks $G$ and zeros.
The matrices $Q_1,\dots,Q_5$, $G_1,G_2,G_3$, $J_3$ and $P_n$ are defined in
the text before this table.}
\label{tab:witness}
\begin{tabular}{cllcc}
\toprule
case & $P$ & $J$ & $G$ & $k$\\
\midrule
(1) & $Q_1$ & $1,2,3,4,5$ & $G_1$ & $10$\\
(2) & $Q_2$ & $2,3,4,5$ & $G_2$ & $8$\\
(3) & $Q_3$ & $2,3,4,5$ & $G_3$ & $8$\\
(4) & $Q_5$ & $3,6,4,5$ & $G_3$ & $8$\\
(5) & $P_n$ for $n=5,6,7$ & $1,n-1,n$ & $J_3$ & $6$\\
\bottomrule
\end{tabular}
\end{table}

\begin{lemma}\label{lem:witness}
The statements of Table~\ref{tab:witness} are true.
For $P=Q_4$, the matrix of second derivatives of $\perm_5$ with the rows and
the columns
\[
(3,5),(4,5),(5,5),(3,2),(4,2),(5,2)\quad\text{and}\quad
(3,2),(4,2),(5,2),(3,5),(4,5),(5,5)
\]
consists of two diagonal blocks $2J_3$ and zeros; here $k=6$.
All these statements hold also for the transposed matrices and cells.
In each case the determinant is, up to sign, a power of $2$.
\end{lemma}

\begin{proof}
The second derivative of $\perm_n$ in two cells in different rows and
columns is the permanent of the matrix without these rows and columns.
It is zero for two cells in the same row or the same column.
The proof is a direct computation.
\end{proof}

We use the theorem of K\H{o}nig: if a set of cells contains no matching of
size $r+1$, then $r$ lines cover it.
The formal proof derives the necessary cases from the theorem of
Hall~\cite{Hall}.
Let $s=|S|$. Then $s\ge d$ by Lemma~\ref{lem:torus}(1), and $d\ge n^2-h$.

\begin{proof}[Proof of Theorem~\ref{thm:main} for $n=5$]
Assume $h\le 18$. Then $d\ge 7$ and $c\le s-7$.
By Lemma~\ref{lem:S}(1) and the theorem of K\H{o}nig, three lines cover $S$.
Thus $s\le 15$.
Two rows and one column cover $13$ cells, and also one row and two columns.

Let $s\ge 14$. Then the three lines are three rows or three columns, and $S$
contains all their cells with at most one exception.
We can move the exception to the cell $(1,5)$.
Thus $S$ contains a copy of $Q_1$ or of $Q_1^{\T}$.
Lemma~\ref{lem:minor} and Lemma~\ref{lem:witness} give
$h\ge 35-d\ge 35-s\ge 20$.

Let $s=13$. If the three lines are three rows, then $S$ contains all their
cells with two exceptions. We can move the exceptions to two of the cells
$(1,4),(1,5),(2,5)$. Thus $S$ contains a copy of $Q_2$.
If the three lines are two rows and one column, then $S$ contains all their
cells, and this is a copy of $Q_3$.
The other cases are the transposed cases.
Lemma~\ref{lem:minor} and Lemma~\ref{lem:witness} give $h\ge 33-d\ge 20$.

Let $11\le s\le 12$.
Assume first that the three lines are three rows. At most four of their
cells are not in $S$.
If all cells of one of these rows are in $S$, then the other two rows
contain cells of $S$ in two different columns, and $S$ contains a copy of
$P_5$.
If not, then each of the three rows has at least three cells in $S$, and
one row has four cells in $S$. Let $j$ be the column of its cell that is not
in $S$.
If $S$ has a cell in the column $j$, then $S$ contains a copy of $P_5$.
If the column $j$ has no cell of $S$, then $S$ is in three rows and four
columns, with at most one exception, and $S$ contains a copy of $P_Z$.
Then $c\ge 6$ by Lemma~\ref{lem:S}(5), but $c\le s-7\le 5$.
Assume now that the three lines are two rows and one column. At most two of
their cells are not in $S$.
Then $S$ contains a copy of $P_5$, or $S$ is the set of the ones of a copy
of $Q_4$.
The other cases are the transposed cases.
In the cases with $P_5$ and $Q_4$, Lemma~\ref{lem:minor} and
Lemma~\ref{lem:witness} give $h\ge 31-d\ge 19$.

Let $s\le 10$.
If $S$ contains a matching of size $3$, then Lemma~\ref{lem:S}(2) gives
$h\ge 29-d\ge 19$.
If not, then two lines cover $S$.
If $s=10$, then $S$ is the set of all cells of two rows or of two columns,
and $c\ge 4$ by Lemma~\ref{lem:S}(4). But $c\le s-7=3$.
If $s\le 9$, then $S$ contains a matching of size $2$, because $s\ge 7$.
Then $c\ge 3$ by Lemma~\ref{lem:S}(3). But $c\le s-7\le 2$.

Each case contradicts $h\le 18$. Thus $h\ge 19$ and $m\ge 20$.
\end{proof}

\begin{proof}[Proof of Theorem~\ref{thm:main} for $n=6$]
Assume $h\le 21$. Then $d\ge 15$ and $c\le s-15$.
By Lemma~\ref{lem:S}(1) and the theorem of K\H{o}nig, four lines cover $S$.
Thus $s\le 24$.

Let $s\ge 23$. Then the four lines are four rows or four columns, and $S$
contains all their cells with at most one exception.
We can move the exception to the cell $(1,6)$.
Thus $S$ contains a copy of $Q_5$ or of $Q_5^{\T}$.
Lemma~\ref{lem:minor} and Lemma~\ref{lem:witness} give
$2h\ge 96-2d\ge 96-2s\ge 48$.

Let $21\le s\le 22$.
The four lines are four rows with at most three cells not in $S$, or three
rows and one column with all cells in $S$, or the transposed cases.
In the first case, all cells of one of the four rows are in $S$, and each of
the other three rows has at least three cells in $S$.
In each case $S$ contains a copy of $P_6$ or of $P_6^{\T}$.
Lemma~\ref{lem:minor} and Lemma~\ref{lem:witness} give
$2h\ge 90-2d\ge 46$.

Let $s\le 20$.
If $S$ contains a matching of size $4$, then Lemma~\ref{lem:S}(2) gives
$2h\ge 84-2d\ge 44$.
If not, then three lines cover $S$, and $s\le 18$.
If $s=18$, then $S$ is the set of all cells of three rows or of three
columns, and $c\ge 4$ by Lemma~\ref{lem:S}(4). But $c\le s-15=3$.
If $s\le 17$, then $S$ contains a matching of size $3$, because $s\ge 15$.
Then $c\ge 3$ by Lemma~\ref{lem:S}(3). But $c\le s-15\le 2$.

Each case contradicts $h\le 21$. Thus $h\ge 22$ and $m\ge 23$.
\end{proof}

\begin{proof}[Proof of Theorem~\ref{thm:main} for $n=7$]
Assume $h\le 24$. Then $d\ge 25$ and $c\le s-25$.
By Lemma~\ref{lem:S}(1) and the theorem of K\H{o}nig, five lines cover $S$.
Thus $s\le 35$.

Let $s\ge 33$. Then the five lines are five rows or five columns, and at
most two of their cells are not in $S$.
All cells of one of the five rows are in $S$, and each of the other four
rows has at least five cells in $S$.
Thus $S$ contains a copy of $P_7$ or of $P_7^{\T}$.
Lemma~\ref{lem:minor} and Lemma~\ref{lem:witness} give
$h\ge 61-d\ge 61-s\ge 26$.

Let $s\le 32$.
If $S$ contains a matching of size $5$, then Lemma~\ref{lem:S}(2) gives
$h\ge 57-d\ge 25$.
If not, then four lines cover $S$, and $s\le 28$.
If $s=28$, then $S$ is the set of all cells of four rows or of four columns,
and $c\ge 4$ by Lemma~\ref{lem:S}(4). But $c\le s-25=3$.
If $s\le 27$, then $S$ contains a matching of size $4$, because $s\ge 25$.
Then $c\ge 3$ by Lemma~\ref{lem:S}(3). But $c\le s-25\le 2$.

Each case contradicts $h\le 24$. Thus $h\ge 25$ and $m\ge 26$.
\end{proof}

\section{Formalization}

The formal proofs are in the repository
\url{https://github.com/CeadeS/perm5}.
The version v0.3.0 of the repository is archived at Zenodo with the DOI
\href{https://doi.org/10.5281/zenodo.25216162}{\texttt{10.5281/zenodo.25216162}}.
This is the version that this paper describes.
They use Lean~4~\cite{Lean4} (version 4.36.0) and Mathlib~\cite{Mathlib}.
The main theorems are \texttt{Perm5.rdc\_perm5\_ge\_20},
\texttt{Perm6.rdc\_perm6\_ge\_23} and \texttt{Perm7.rdc\_perm7\_ge\_26}.
The permanent is \texttt{Matrix.permanent} from Mathlib.
The formal statements are the three cases of Theorem~\ref{thm:main}.
The repository also contains the same statements for
$\det(A_0+A_1(X))=\kappa\perm_n(X)$ with a nonzero scalar $\kappa$.

The formal proofs have approximately $7300$ lines.
They contain no \texttt{sorry}.
The command \texttt{\#print axioms} shows the axioms \texttt{propext},
\texttt{Classical.choice} and \texttt{Quot.sound} only.
The computations of Lemma~\ref{lem:witness} and the Hessian values in the
proof of Lemma~\ref{lem:S} are done in the kernel with the tactic
\texttt{decide}, over the integers.
The tactic \texttt{native\_decide} is not used.
In the formal proofs, the partial derivatives of $\perm_n$ are written as
iterated finite differences. This is correct because $\perm_n$ has degree at
most $1$ in each variable.
The formal proofs for $n=5$ and $n=6$ use special versions of
Lemma~\ref{lem:line} and Lemma~\ref{lem:cubic} for these two values of $n$.
The formal proof for $n=7$ uses the general versions.

Four kernel implementations accepted the proofs:
the kernel of Lean,
the program \texttt{leanchecker} that is supplied with Lean,
Lean4Lean~\cite{Lean4Lean}, and
nanoda~\cite{nanoda}.
Lean4Lean checked all declarations of the repository.
nanoda checked the main theorems and all declarations on which they depend,
which includes the necessary part of Mathlib.
The repository contains the script that runs these checks.

\section{Two consequences}

This section is not formalized.

\subsection*{Algebraic branching programs}

An \emph{algebraic branching program} is a finite directed graph without
directed cycles, with two special vertices, the source and the sink.
Each edge has a label of the form $\alpha+\ell(X)$ with $\alpha\in\F$ and a
linear form $\ell$.
The program computes the sum, over all directed paths from the source to
the sink, of the products of the labels of the path.

\begin{corollary}\label{cor:abp}
Let $\F$ be an infinite field with $2\ne 0$.
Each algebraic branching program that computes $\perm_n$ has at least $21$
vertices if $n=5$, at least $24$ vertices if $n=6$, and at least $27$
vertices if $n=7$.
\end{corollary}

\begin{proof}
We can remove each vertex that is not on a path from the source to the sink.
Let $v_1,\dots,v_s$ be the vertices, in an order such that $v_1$ is the
source, $v_s$ is the sink, and each edge goes from $v_i$ to $v_j$ with $i<j$.
Let $L$ be the $s\times s$ matrix whose entry $(i,j)$ is the sum of the
labels of the edges from $v_i$ to $v_j$.
The computed polynomial is the entry $(1,s)$ of $\sum_kL^k=(I-L)^{-1}$.
The matrix $I-L$ is upper triangular with diagonal entries $1$.
By the rule of Cramer, the entry $(1,s)$ of its inverse is
$(-1)^{s+1}\det M$, where $M$ is the matrix $I-L$ without its last row and
its first column.
Thus $\det M=\pm\perm_n$. The size of $M$ is $m=s-1$, and $M=A_0+A_1(X)$.
The matrix $M$ without its first row and its last column is upper
triangular with diagonal entries $1$. Thus $\rank A_0\ge m-1$.
If the sign is $-1$, multiply the first row of $M$ by $-1$.
Theorem~\ref{thm:main} gives $s-1\ge 20$, $23$ or $26$.
\end{proof}

\subsection*{Representations over the complex numbers}

\begin{proposition}\label{prop:regular}
Each determinantal representation of $\perm_n$ over $\C$ with $n\ge 3$ is
regular.
\end{proposition}

\begin{proof}
This is the argument of Alper, Bogart and Velasco~\cite{ABV}.
Let $A=A_0+A_1$ be a representation of size $m$ and assume
$\rank A_0\le m-2$.
The set $R$ of $m\times m$ matrices of rank at most $m-2$ is an irreducible
variety of codimension $4$, and all first partial derivatives of $\det$ are
zero on $R$.
Thus the gradient of $\perm_n=\det\circ A$ is zero on $A^{-1}(R)$.
The set $A^{-1}(R)$ contains $0$, and each of its irreducible components has
codimension at most $4$.
But the singular locus of the hypersurface $\perm_n=0$ has codimension at
least $5$ for $n\ge 3$; see von zur Gathen~\cite{vzGathen} and
\cite[Theorem~4.14]{BCMV}.
This is a contradiction.
Thus $\rank A_0\ge m-1$, and $\rank A_0\le m-1$ because $\det A_0=0$.
\end{proof}

\begin{corollary}
$\dc_{\C}(\perm_5)\ge 20$, $\dc_{\C}(\perm_6)\ge 23$ and
$\dc_{\C}(\perm_7)\ge 26$.
\end{corollary}

\begin{proof}
Use Proposition~\ref{prop:regular} and Theorem~\ref{thm:main}.
\end{proof}

\paragraph{Use of AI tools.}
AI tools were used to find the proofs, to write the Lean code and to prepare
this text.
The claim that Theorem~\ref{thm:main} is correct depends only on the kernel
checks of the formal proofs.

\end{document}